\documentclass{aastex631}
\usepackage{graphicx}
\usepackage{dcolumn}
\usepackage{bm}
\usepackage{color}
\usepackage[normalem]{ulem} 
\hypersetup{
  colorlinks=true,        
  linkcolor=blue,         
  citecolor=cyan,         
}

\usepackage{amsmath}
\usepackage{amssymb}\usepackage{amsmath,amssymb,amsthm,mathrsfs,amsfonts,dsfont}
\usepackage{gensymb}
\usepackage{mathrsfs}
\usepackage{enumitem}
\usepackage{cuted}
\usepackage[T1]{fontenc}
\usepackage{diagbox}
\usepackage{float}

\def\beq{\begin{equation}}
\def\eeq{\end{equation}}
\def\bea{\begin{eqnarray}}
\def\eea{\end{eqnarray}}

\def\d{\mathrm{d}}

\def\opava{Research Centre for Theoretical Physics and Astrophysics, Institute of Physics, Silesian University in Opava, Bezru\v covo n\' am. 13, CZ-74601 Opava, Czech Republic}
\def\harbin{School of Physics, Harbin Institute of Technology, Harbin 150001, People’s Republic of China}

\begin{document}

\title{Time-dependent unmagnetized wind injection into a magnetized accretion torus: GRMHD simulations}
\author[0000-0002-4397-2841]{Dilshodbek Bardiev}
\email{bagandikovic@gmail.com} 
\affiliation{Ulugh Beg Astronomical Institute, Astronomy St. 33, Tashkent 100052, Uzbekistan}
\affiliation{\opava}
\affiliation{\harbin}
\author[0000-0002-8131-6730]{Yosuke Mizuno}
\email{mizuno@sjtu.edu.cn}
\affiliation{Tsung-Dao Lee Institute, Shanghai Jiao Tong University, 1 Lisuo Road, Shanghai 201210, PR China}
\affiliation{School of Physics \& Astronomy, Shanghai Jiao-Tong University, 800 Dongchuan Road, Shanghai, 200240, PR China}
\affiliation{Key Laboratory for Particle Physics, Astrophysics and Cosmology, Shanghai Key Laboratory for Particle Physics and Cosmology, Shanghai Jiao-Tong University, 800 Dongchuan Road, Shanghai, 200240, PR China}
\affiliation{Institut f\"{u}r Theoretische Physik, Goethe Universit\"{a}t, Max-von-Laue-Str. 1, D-60438 Frankfurt am Main, Germany}
\author[0000-0002-1232-610X]{Bobomurat Ahmedov}
\email{ahmedov@astrin.uz} 
\affiliation{Institute of Theoretical Physics, National University of Uzbekistan, Tashkent 100174, Uzbekistan}
\affiliation{\harbin}
\affiliation{Institute for Advanced Studies, New Uzbekistan University, Movarounnahr str. 1, Tashkent 100000, Uzbekistan}
\date{\today}

%
\begin{abstract}
In this work, we utilize two-dimensional general relativistic magnetohydrodynamic (GRMHD) simulations to study the interaction between a pre-existing hydrostatic equilibrium torus and an external wind injected from large radii. We employ a Schwarzschild black hole to isolate the effects of time-dependent injection without the complexity of black hole spin. After allowing the initial torus to fully evolve to be turbulent by the magneto-rotational instability for $t = 10{,}000\,GM/c^3$, we activate a wind injection scheme at $r_{\rm inj} = 1000\,GM/c^2$. We investigate three distinct injection profiles: (1) a constant steady wind, (2) a sinusoidal wind modulated at a characteristic frequency, and (3) an exponentially decaying wind representing a transient fueling event. 
We find that the accretion flow converts the periodic injection into a harmonic series that is strongest near the injection radius, and that sustained injection of unmagnetized material raises the plasma $\beta$ at $r\simeq600$--$900M$ by a factor of about $6$--$12$.
This is accompanied by a suppression of the horizon accretion rate to $0.1$--$0.6$ of the no-injection value at late times, which is not seen for transient injection.
Therefore, external mass loading does not enhance accretion onto the central object when the incoming material is not magnetized. The majority of matter is blown off by disk wind.
\end{abstract}

\section*{Introduction}

Accretion onto compact objects powers some of the most energetic
phenomena in the universe, ranging from X-ray binaries to active
galactic nuclei (AGN). The variability observed in these systems
occurs across a wide range of timescales, often attributed to internal
instabilities within the accretion flow, such as the magnetorotational
instability (MRI; \citealt{Bal-Haw:1991:APJ:}), thermal-viscous
instabilities \citep[e.g.,][]{Lasota:2001:NewAR:, Hameury:2020:ASR:}, or
relativistic precession
\citep[e.g.,][]{Stella-Vietri:1998:APJL:, Ingram-etal:2009:MNRAS:}.
While internal dynamics are crucial, the external supply of mass and
angular momentum also plays a significant role in shaping the accretion
rate $\dot{M}$ and the resulting radiative output.

In many astrophysical systems, this external supply arrives not as a
steady inflow from a pre-existing disk, but as a wind captured from a
companion or from the surrounding stellar population. In wind-fed
high-mass X-ray binaries, a compact object accretes a small fraction of
the line-driven wind \citep{Castor-etal:1975:APJ:} of an OB-type
companion via Bondi-Hoyle-Lyttleton capture
\citep{Hoyle-Lyttleton:1939, Bondi:1952}
\citep[e.g.,][]{Walter-etal:2015:AARv:}, and the strong flaring of the
supergiant fast X-ray transients is commonly linked to clumpy winds
\citep{Sidoli-Paizis:2018:MNRAS:, Oskinova-etal:2012:MNRAS:}.
Symbiotic binaries present an analogous scenario at lower accretion
rates, in which a white dwarf captures the slow wind of an evolved
red-giant companion \citep{Luna-etal:2013:BASI:}. At the supermassive
end, the accretion flow onto Sagittarius A* is understood to be fed
predominantly by the collective winds of the young, massive stars
orbiting within its sphere of influence, a picture developed through
both semi-analytic modeling \citep{Quataert:2004:APJ:} and hydrodynamic
simulation \citep{Cuadra-etal:2006:MNRAS:, Cuadra-etal:2008:MNRAS:, Calderon2025}, and
more recently extended to horizon-scale GRMHD simulations that couple the large-scale
wind-fed flow directly to the black hole
\citep{Ressler-etal:2018:MNRAS:, Ressler-etal:2020:APJL:}. Simulations
of this kind are also a main theoretical tool for interpreting the
horizon-scale observations of M87* and Sgr~A*
\citep{EHT:2019:APJL:V, EHT:2022:APJL:SgrA1}.
In each of these systems, the captured material need not share the
angular momentum or magnetization of any pre-existing accretion flow,
raising the question of how such externally-supplied, dynamically
distinct material alters the accretion flow it joins.

A simpler model of wind-fed accretion is the low-angular-momentum
accretion flow, relevant to X-ray binaries and wind-fed low-luminosity
AGN, in which the gas often lacks sufficient angular momentum to form
a standard accretion disk. Such flows have been studied with GRMHD simulations of tori with reduced
angular momentum, which find a dependence of the density and
temperature structure on the angular momentum
\citep{Dihingia-Mizuno:2024}, and the formation of standing shocks and
thermally or magnetically driven jets and outflows, depending on the
type of transonic solution and on the magnetization
\citep{Dihingia-etal:2025, Dihingia-etal:2026}. The closest to the
present setup is \citet{Olivares-etal:2023}, who perturbed a rotating
transonic hydrodynamic flow from a spherical boundary at $1000M$ and
found that the injected fluctuations are amplified and extend to
higher frequencies than the input spectrum, producing a red-noise
spectrum in $\dot M$. These simulations are, however,
hydrodynamic or start from prescribed flow solutions, and none follows
the response of a magnetized, MRI-turbulent torus to the mass supply
itself.

Existing GRMHD studies of mass injection into an accretion flow have
largely focused on constant or monotonically time-varying injection
rates -- for example, a declining injection profile motivated by the
fallback rate of a tidally disrupted star
\citep{Rees:1988:Nature:, Dai-etal:2018:APJL:, Curd-Narayan:2023:MNRAS:}.
Periodic or otherwise structured time-dependence, as would arise from
the orbital modulation of wind capture in an eccentric or inclined
binary, or from the discrete orbits of individual wind-emitting stars in
a nuclear cluster, remains comparatively unexplored at the level of
horizon-scale GRMHD simulations.
In this work, we isolate the response of an MRI-turbulent accretion flow
to three idealized, distinct forms of external mass injection --
constant, sinusoidal, and exponentially decaying -- imposed on an
otherwise identical initial torus, in order to identify which features
of the disk's response are generic to external mass loading and which are
specific to the time-dependence of the injection itself.

The paper is organized as follows. Section~\ref{sec:methods:code}
describes the numerical setup, the initial torus, and the wind-injection
algorithm. Section~\ref{sec:results} presents the results: the time
evolution of the accretion rate and magnetic flux, the averaged radial
profiles and the power-density-spectrum analysis of the periodic response. Section~\ref{sec:discussion} interprets these results, discusses their
astrophysical implications and the limitations of the setup, and
summarizes the conclusions.

\section{Numerical Setup}
\label{sec:methods:code}
We perform simulations using the grid-based GRMHD
code \texttt{HARM} \citep{Gam-etal:2003:APJ:, McKinney2004}, which solves the equations of ideal GRMHD,
\begin{equation}
    \nabla_\mu (\rho u^\mu) = 0, \qquad
    \nabla_\mu T^{\mu\nu} = 0, \qquad
    \nabla_\mu {}^*F^{\mu\nu} = 0,
\end{equation}
on a fixed background spacetime, where $\rho$ is the rest-mass density, $u^\mu$ the fluid 
four-velocity, and $T^{\mu\nu}$ the total energy-momentum tensor including fluid and magnetic 
contributions. We adopt a non-rotating Schwarzschild metric ($a=0$) with mass $M$, in geometric 
units $G=c=M=1$. The domain is discretized on a two-dimensional, axisymmetric grid of 
$800\times400$ zones in modified Kerr-Schild (FMKS) coordinates 
\citep{McKinney2004} with grid parameters $h_{\rm slope}=0.3$, an inner radial boundary at
$r_{\rm in}\simeq1.91M$, placed so that five zones lie inside the event
horizon ($r_{\rm H}=2M$), and an outer radial boundary at
$r_{\rm out}=1200M$.

The fluid obeys an ideal-gas equation of state with an adiabatic index $\gamma=5/3$. \texttt{HARM} uses 
conservative, shock-capturing finite-volume scheme; the magnetic field is maintained 
divergence-free via constrained transport scheme \citep{Evans-Hawley:1988, Toth:2000}, and primitive 
variables are recovered from conserved quantities following \citet{Noble-etal:2006:APJ:}.

To prevent the evolution of a vacuum, we impose radius-dependent floors on the density and 
internal energy, following a characteristic-radius steepening prescription, defining:
\begin{equation}
    f(r) \equiv r^{-2}\left(1 + \frac{r}{r_{ \rm f}}\right)^{-1},
\end{equation}
the floors are $\rho_{\rm floor}(r)=\rho_{\rm floor,0}\,f(r)$ and
$u_{\rm floor}(r)=u_{\rm floor,0}\,f(r)^{\gamma}$, with $r_{\rm f}=10M$,
$\rho_{\rm floor,0}=10^{-6}$ and $u_{\rm floor,0}=10^{-8}$ in code units.
The floors therefore scale as $r^{-2}$ inside $r\sim r_{\rm f}$ and as
$r^{-3}$ at larger radii, with an additional hard floor of $10^{-20}$ on
both $\rho$ and $u$. A magnetization limit
$\sigma\equiv b^2/\rho\le\sigma_{\max}=100$ and a temperature limit
$u/\rho\le100$ are enforced in the same step, by raising the density where
they would otherwise be exceeded, to bound the magnetization in
low-density funnel regions \citep{McKinney2012}.

\subsection{Initial Conditions: hydrostatic equilibrium Torus}
\label{sec:methods:torus}
The simulation domain is initialized with an equilibrium Fishbone-Moncrief (FM) torus 
\citep{Fis-Mon:1976:APJ:, Abr-etal:1978:ASTRA:}, defined by constant specific angular momentum 
$u^t u_\phi = \mathrm{const}$, with inner edge $r_{\rm in}=12M$ and pressure maximum at 
$r_{\rm max}=25M$, following a polytropic equation of state $P=K\rho^{\gamma}$ with the same 
$\gamma=5/3$ used in the dynamical evolution. We refer to this simulation model as
\textit{No-injection} in the paper. 
The internal energy is seeded with a $4\%$ random 
perturbation to break symmetry and excite the growth of the magnetorotational instability (MRI).

We thread the torus with a weak, purely poloidal magnetic field derived from a single non-zero 
covariant component of the vector potential. In our axisymmetric (2D) setup this reduces to
\begin{equation}
    A_\phi \;\propto\; \max\!\left(\frac{\rho}{\rho_{\rm max}},\ 0\right).
\end{equation}
Thus, the field directly traces the torus density distribution, vanishing at its edge where 
$\rho\to0$; no additional net vertical flux is imposed. The field is normalized such that the minimum plasma beta,  
 the ratio of the maximum gas pressure to the maximum magnetic pressure over the domain is
\begin{equation}
    \beta_{\min} \;\equiv\; \frac{P_{\rm gas,max}}{P_{\rm mag,max}} \;=\; 100,
\end{equation}
so that the initial torus is only weakly perturbed by the field, though no longer in stable 
equilibrium and subject to the MRI 
\citep{Bal-Haw:1991:APJ:}. 

\subsection{Wind Injection Algorithm}
\label{sec:wind_algorithm}

To model external mass feeding, we first evolve a magnetized torus up to $t=10{,}000\,M$ to allow the MRI to saturate and establish a quasi-steady turbulent accretion flow (Section~\ref{sec:methods:torus}). 
The state at this time is saved as a restart file and used as the common initial condition 
for each of the wind-injection production runs described below.

From this point, we reset the primitive variables at every timestep within a 
quasi-equatorial annular shell centered at $r_{\rm inj}=1000\,M$, of radial half-width 
$\Delta r = 10\,M$, restricted to polar angles $0.47\pi \le \theta \le 0.53\pi$ (approximately 
$\pm5^\circ$ from the disk midplane).
Density, internal energy, and radial and azimuthal 
velocities are unconditionally overwritten within this region at each timestep, regardless of the 
locally evolved density; magnetic field components are left untouched, so injected material is 
magnetized only by advection with the pre-existing field via flux freezing.

The wind density follows a spherical fallback scaling $\rho_w \propto r^{-2}$, with injection 
primitives\footnote{Here $\tilde u^{i}$ denotes the primitive relative-velocity components used 
internally by \texttt{HARM} (the normal-observer-frame velocity, related to the contravariant 
four-velocity $u^\mu$ through the lapse and shift of the coordinate foliation), and should not be 
confused with the physical four-velocity components $u^\mu$ used in Section~\ref{sec:methods:torus} 
to specify the hydrostatic equilibrium of torus.}
\begin{align}
    \rho_w(r,t) &= \rho_0 \left(\frac{r_{\rm inj}}{r}\right)^{2} \mathcal{T}(t), \\
    u_w(r,t) &= \frac{\rho_w(r,t)\, c_s^2}{(\gamma-1)^2}, \\
    \tilde u^r_w(r,t) &= -v_{\rm inj}\sqrt{\frac{r_{\rm inj}}{r}}\, \mathcal{T}(t), \\
    \tilde u^\theta_w(r,t) &= \tilde u^\phi_w(r,t)= 0, 
\end{align}
where
    $\rho_0 = 10^{-7}$, $r_{\rm inj} = 1000\,M$, $v_{\rm inj} = 10^{-3}\,c$, $c_s^2 = 10^{-9}\,c^2$, and $\gamma = 5/3$.

We consider three time-dependence factors $\mathcal{T}(t)$, each corresponding to a separate 
compiled model:
\begin{enumerate}
    \item \textbf{Constant (\texttt{Const}):} $\mathcal{T}(t) = 1$.
    \item \textbf{Sinusoidal (\texttt{Sinus}):} 
    $\mathcal{T}(t) = A_{\rm off} + A_{\rm amp}\sin(\omega t)$, 
    with $A_{\rm off}=1.0$, $A_{\rm amp}=0.5$, and period $P=2\pi/\omega=5000\,M$.
    \item \textbf{Decaying (\texttt{Decay}):} 
    $\mathcal{T}(t) = \exp(-t/\tau_{\rm decay})$, with $\tau_{\rm decay}=50{,}000\,M$.
\end{enumerate}
In all cases, $\mathcal{T}(t)$ is clamped to a small positive floor to avoid unphysical negative 
densities. A fourth, \texttt{No-injection} model, in which the post-relaxation restart is simply evolved 
further time without any injection, serves as the control case in our comparison. 

\section{Results}
\label{sec:results}

\subsection{Time evolution of parameters}
\label{sec:results_evol}

\begin{figure}
    \centering
    \includegraphics[width=0.95\linewidth]{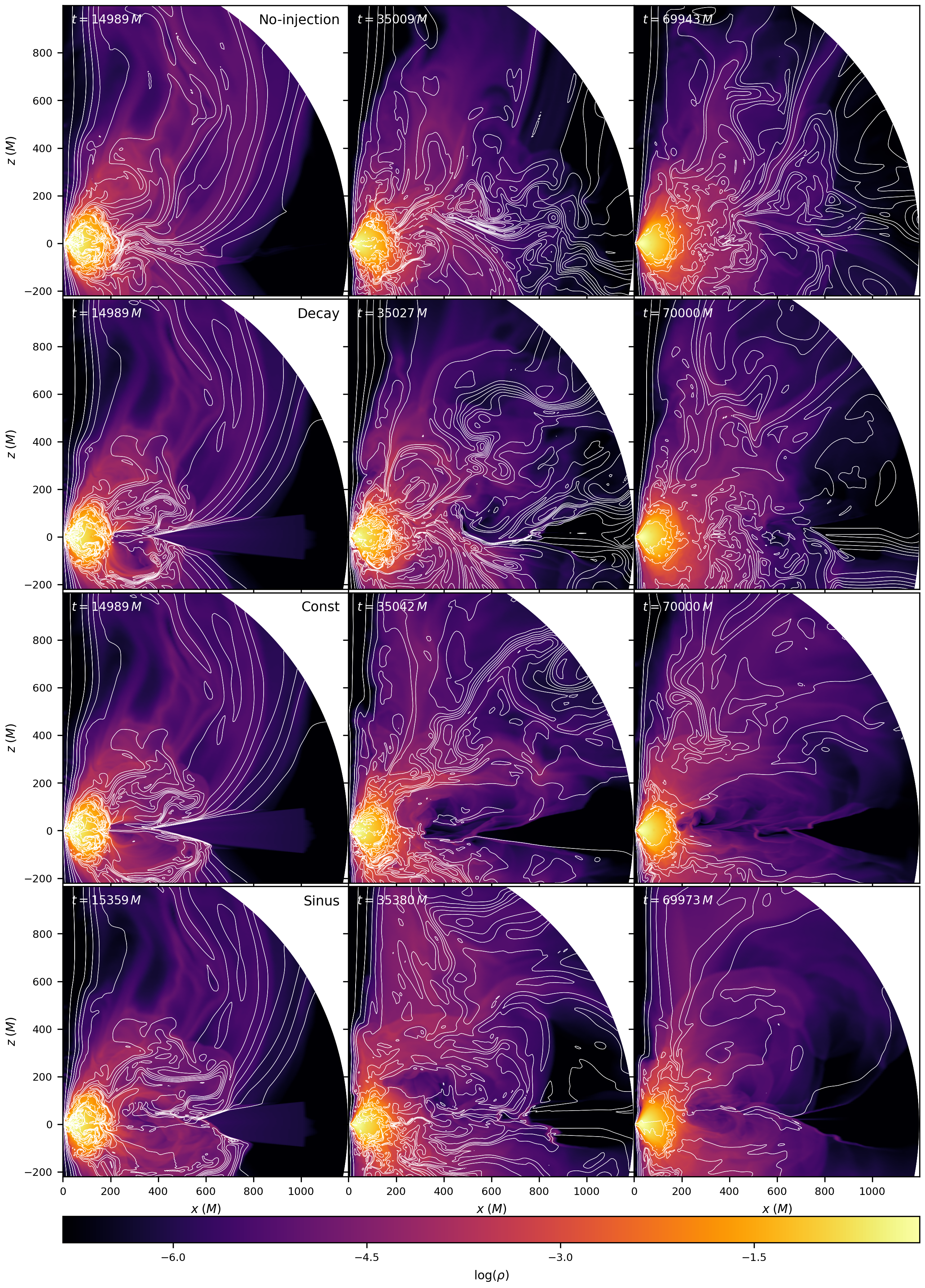}
      \caption{Poloidal ($x$--$z$) slices of rest-mass density
    (color, log scale) for the four wind-injection models --- \textit{No-injection}, \textit{Decay}, \textit{Const}, and \textit{Sinus} (top to bottom) --- at three representative
    times (left to right). White contours trace the phi-averaged poloidal
    magnetic field lines. At the top-left corner, the time frame of each subplot is shown.}
    \label{2d-density}
\end{figure}

We begin our description of the results with the two-dimensional poloidal distribution of physical quantities shown in Fig.~\ref{2d-density} for all models.
In all models, once the simulation begins, due to the growth of MRI the hydrostatic equilibrium torus starts to expand, spreading low-density matter across nearly the entire computational domain, with a small fraction leaking out through the outer boundary. 
Nonetheless, the bulk of the torus material remains concentrated near the pressure maximum radius $r_{\max}$. 
Magnetic field lines are ordered and have a parabolic shape near the horizon; in other regions, it has chaotic behavior. 
One can notice that the injected wind material has no magnetic field lines, as we inject non-magnetized matter --a qualitative effect that visibly weakens the magnetic field in the torus regions when the wind hits, which we quantify below (Section~\ref{sec:beta_quant}).
The injected matter has a comparatively lower density than the torus; therefore, it cannot deliver significant dynamical disruption to the torus on its own, consistent with our earlier finding that a low-density outer torus acting as a wind leaves the evolution of a denser inner torus essentially unchanged \citep{Bardiev:apj:2022}. Nonetheless, as we show in Section~\ref{sec:beta_quant}, even this dynamically minor mass loading measurably weakens the local magnetic field, with consequences for the accretion rate that a purely dynamical argument would not predict. 
The resolution of the MRI is assessed with the quality factor $Q_\theta$,
the number of grid cells per fastest-growing MRI wavelength in the
$\theta$-direction. Appendix~\ref{sec:mri_quality} shows that $Q_\theta$ is
nearly the same in all four models, so the wind injection does not change
the effective MRI resolution, although a substantial part of the disk body
is only marginally resolved in every model.

\begin{figure}
    \centering
    \includegraphics[width=\linewidth]{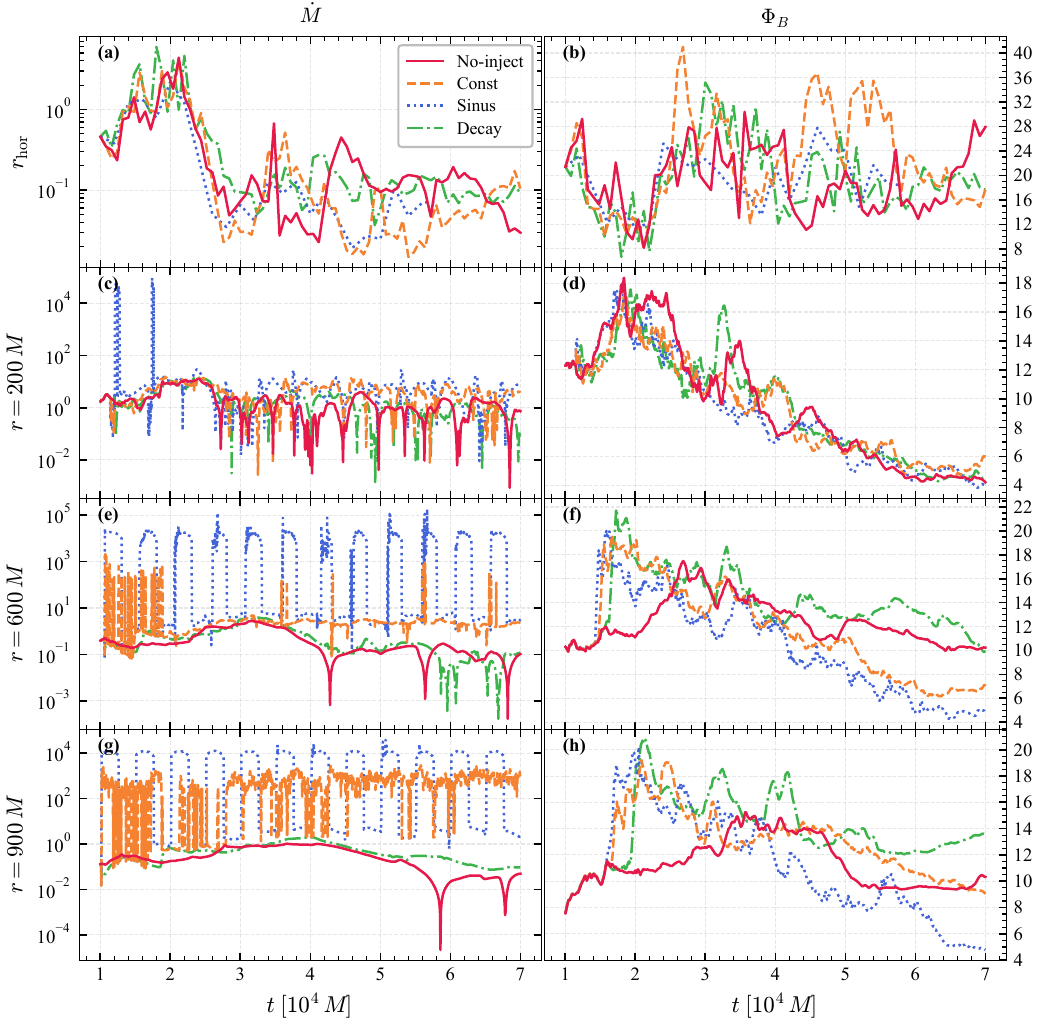}
    \caption{Time evolution of the mass accretion rate $\dot{M}$ (left column) and
magnetic flux $\Phi_B$ (right column), evaluated at four radii: 
$r=r_H$ (horizon), $r=200M$, $r=600M$, and $r=900M$
(top to bottom rows). Time is given in units of $10^4\,M$. $\dot{M}$ is shown
in absolute value on a logarithmic scale; $\Phi_B$ at the horizon has been
median-filtered (5-MAD threshold) to remove spurious spikes. Different colors
correspond to different wind-injection models.}
    \label{fig:mdot_phi}
\end{figure}

Time-dependent diagnostics are drawn from two complementary outputs of the simulation.
Horizon-penetrating quantities ($\dot{M}$, $\Phi_B$ at horizon) are recorded directly during the run and written to a log file at a fixed cadence of $0.2\,M$.
Diagnostics at larger radii
($r=200M,\,600M,\,900M$) are instead computed in post-processing from full 2-D dumps (FMKS coordinates, $N_1\times N_2=800\times400$), which are written at intervals of $35\,M$ for all wind-injection models except \texttt{Sinus}, which is dumped every $25\,M$ to adequately resolve its shorter injection period ($P_{\rm sinus}=5000\,M$).

For the dump-based radii, the primitive velocity $v^i$ and magnetic field $B^i$ are converted to the contravariant four-velocity $u^\mu$ and magnetic four-vector $b^\mu$ via the standard 3+1 (ADM) decomposition,
\begin{align}
u^t &= \frac{\Gamma}{\alpha}, \qquad
u^i = v^i - \beta^i u^t,
\end{align}
where $\Gamma=(1-v^2)^{-1/2}$ is the Lorentz factor, $\alpha$ the lapse, and $\beta^i$ the shift, all read directly from the stored metric. At each target radius, quantities are integrated over the polar angle $\theta$ at fixed $r$ (axisymmetric, so the azimuthal integral reduces to a factor of $2\pi$):
\begin{align} \label{eq:mdot-integrated}
\dot{M}(r) &= 2\pi \int \rho\, u^r \sqrt{-g}\;d\theta, \\
\Phi_B(r)  &= \pi \int |B^r| \sqrt{-g}\;d\theta,
\end{align}
with $\sqrt{-g}$ the metric determinant at each grid cell.
The grid point nearest each target radius is
used; because the radial grid is logarithmically spaced
($r=e^{x_1}$), the actual sampled radius can differ slightly from the
nominal target. $\dot{M}$ is plotted in absolute value on a logarithmic scale, since accretion corresponds to $\dot{M}<0$ in this convention.

Horizon-penetrating coordinates introduce occasional numerical spikes in the logged $\Phi_B$ near $r_H$. 
To suppress these without altering the underlying secular trend, a median-absolute-deviation (MAD) filter is applied in post-processing: points more than $5\times\mathrm{MAD}$ from the
median are flagged as outliers and excluded from the plot.
This filtering is applied only to $\Phi_B$ at the horizon; all other panels show the raw diagnostic output.

The large, intermittent spikes visible in $\dot M$ at $r=600\,M$ and
$r=900\,M$ for the \texttt{Sinus} model (Fig.~\ref{fig:mdot_phi}, panels
(e) and (g)) are not numerical artefacts. 
A peak-detection analysis of these diagnostic time series shows that, for the \texttt{Sinus} model, the spikes recur at a mean interval of $t=5076\pm604\,M$ at $r=600\,M$ and $t=5051\pm418\,M$ at $r=900\,M$ -- consistent, to within $1$--$2\%$, with the imposed injection period $P_{\rm inject}=5000\,M$, though individual cycle-to-cycle spacings scatter by $8$--$12\%$, attributable to turbulent phase jitter accumulated as the modulated flow propagates through the disk.
Within each such cycle, the spikes further resolve into closely
spaced sub-peaks, with a median spacing of $t=1037.5\,M$ at $r=600M$ and $t=1100.0\,M$ at $r=900M$ -- a time-domain signature of higher-order harmonic content in the injection response that we quantify directly in Section~\ref{sec:pds}.
The \texttt{Const} model, whose injection rate is constant in time, also shows intermittent $\dot{M}$ spikes at $r=600\,M$ and $900\,M$ (see Fig.~\ref{fig:mdot_phi}), but without any imposed timescale. We attribute these to the intrinsically unsteady response of the flow to a steady source, rather than to the time dependence of the source. The wind is injected cold and supersonically ($v_{\rm inj}=10^{-3}c$ against $c_s\simeq3\times10^{-5}c$, i.e.,\ a Mach number of $\sim30$) and with zero angular momentum, into rotating, MRI-turbulent gas, and the source term resets the state of the shell at every time step. The injected material therefore does not settle into a smooth inflow: it shocks against the ambient disk gas and reaches $r=900\,M$ and $600\,M$ as dense, clumpy streams. Because $\dot{M}(r)$ is a $\theta$-integral of $\rho u^r$ over a turbulent flow in which inflowing and outflowing cells coexist, a single dense clump crossing the sphere produces a spike well above the background level. The \texttt{Const} and \texttt{Sinus} models have the same time-averaged injection rate, $\langle T\rangle=1$, and hence the same cumulative mass loading, which explains why their spike amplitudes are comparable.

The elevated magnetic flux $\Phi_B$ at a large radius in the
wind-injection models and its decline toward the horizon (visible in the right-hand column of Fig.~\ref{fig:mdot_phi}) have a clear temporal structure.
A cross-correlation analysis between $\Phi_B(t)$ at $r=600\,M$ and $r=900\,M$ shows the signal at $r=600\,M$ consistently
\emph{leading} the signal at $r=900\,M$ in all four models (time lag
$2475$--$7385\,M$, correlation $0.80$--$0.95$), indicating that
magnetic flux enhancements propagate \emph{outward} from smaller to larger radius, rather than inward from the injection radius as a naive pile-up/compression picture would suggest. 
This outward propagation is present even in the \texttt{No-injection} case (time lag $7385\,M$), showing it is an intrinsic feature of magnetic flux transport in the MRI-turbulent disk, not a consequence of wind injection. 
The three injection models, however, show a substantially shorter propagation timescale ($t=2475$--$3570\,M$,
roughly $2$--$3$ times faster than  the \texttt{No-injection} case) with comparable or higher correlation strength. 
We interpret this as wind injection accelerating and tightening a pre-existing outward flux-transport process, rather than introducing a qualitatively new mechanism.
\begin{figure}
    \centering
    \includegraphics[width=0.49\linewidth]{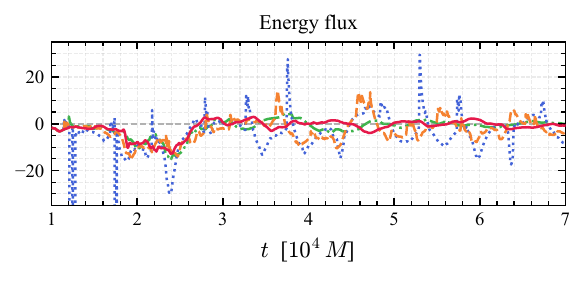}
    \caption{Energy flux at $r=200\,M$. Line styles and colors as in Fig.~\ref{fig:mdot_phi}. }
    \label{edot}
\end{figure}

The energy flux at $r=200\,M$ seen in Fig.~\ref{edot} shows a clear separation between the injection models. 
Over the late-time window ($t=35{,}000$--$70{,}000\,M$), the standard deviation of $\dot E$ is elevated by a factor of $4.2$ (\texttt{Sinus}), $3.3$ (\texttt{Const}), and $1.3$ (\texttt{Decay}) relative to \texttt{No-injection} case, with peak-to-peak amplitude ratios following the same ordering ($5.3\times$, $3.6\times$, and $1.4\times$,
respectively); the same ranking, at reduced amplitude, holds in the early-time window.

\subsubsection{Averaged radial profiles}
\label{sec:beta_quant}
\begin{figure}
    \centering
    \includegraphics[width=\linewidth]{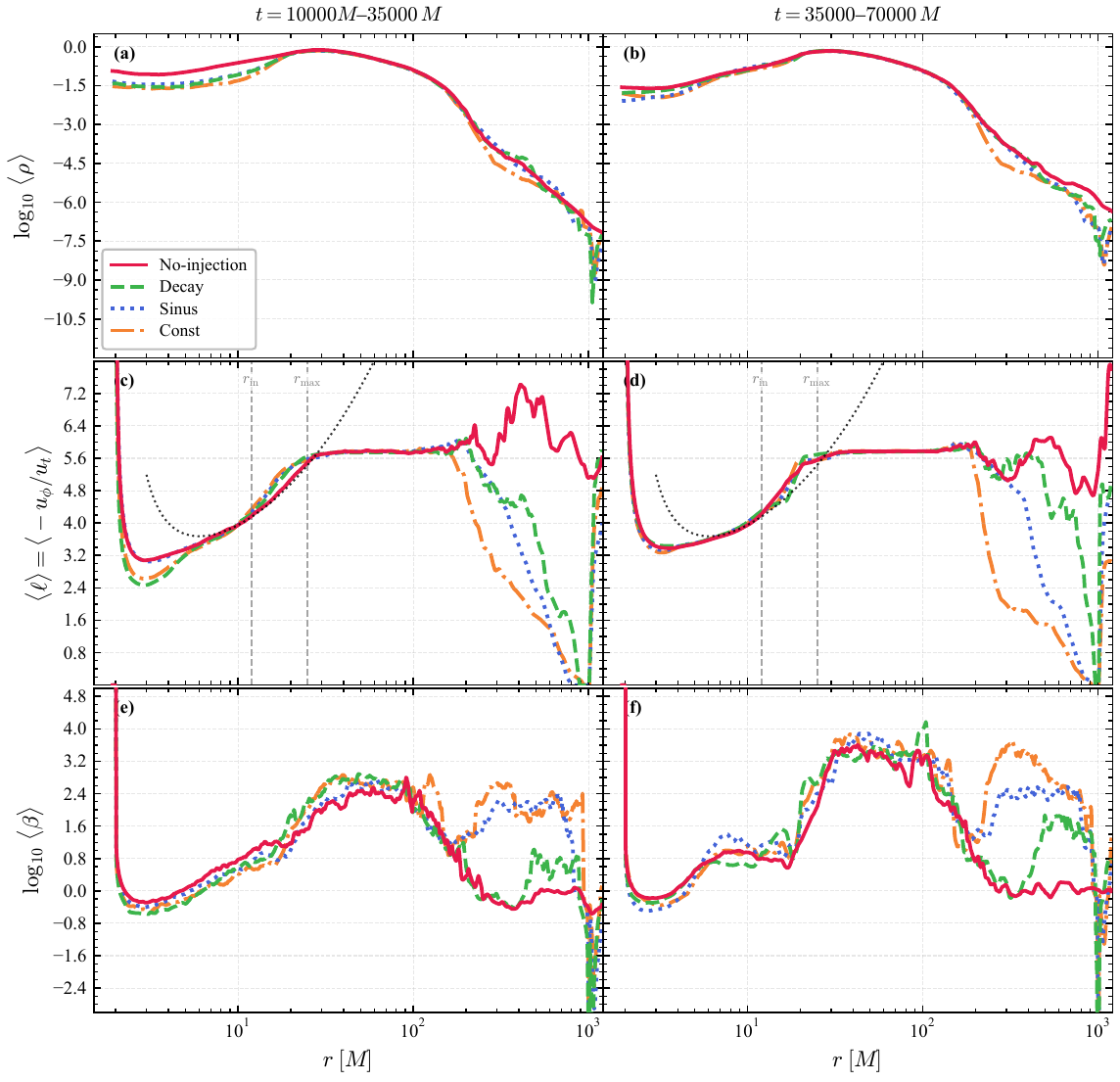}
   \caption{
Time-averaged equatorial radial profiles for the four wind-injection models, compared over two averaging windows: an early interval, $t = 10\,000$--$35\,000\,M$ (left column), and a late interval, $t = 35\,000$--$70\,000\,M$ (right column).
From top to bottom, rows show the density $\langle\rho\rangle$, the specific angular momentum $\langle\ell\rangle = \langle -u_\phi/u_t\rangle$, and the plasma parameter $\langle\beta\rangle = \langle 2P/b^2\rangle$, each averaged over $N$ dumps within the corresponding time window. 
In the angular-momentum plots, the black dotted curve marks the Keplerian value for circular geodesics, $\ell_{\rm K}(r) = r^{3/2}/(r-2M)$; vertical dashed lines indicate the torus inner edge ($r_{\rm in}=12\,M$) and the location of the density maximum ($r_{\rm max}=25\,M$) of the initial torus. 
}
    \label{fig:profiles}
\end{figure}

The time-averaged equatorial radial profiles are constructed by extracting each primitive variable at the equatorial grid index and averaging over $N$ dumps spanning $t \in [t_{\min}, t_{\max}]$:
\begin{align}
    \langle \rho \rangle(r) &= \frac{1}{N}\sum_{n=1}^{N} \rho\big(r,\theta_{\rm eq},t_n\big), \\[4pt]
    \langle \ell \rangle(r) &=  \frac{1}{N}\sum_{n=1}^{N}
    \left(-\frac{u_\phi}{u_t}\right)\bigg|_{r,\theta_{\rm eq},t_n}
    = \frac{1}{N}\sum_{n=1}^{N}
    \frac{g_{\phi\phi}\,u^\phi}{-u_t}\bigg|_{r,\theta_{\rm eq},t_n}, \\[4pt]
    \langle \beta \rangle(r) &= \frac{2\,\langle P \rangle(r)}{\langle b^2 \rangle(r)}, \label{avg-beta}
\end{align}
where $ \langle P \rangle(r) = \frac{1}{N}\sum_{n=1}^{N} (\gamma-1)\,u_{\rm int}\big(r,\theta_{\rm eq},t_n\big),$ $\gamma = 5/3$ is the adiabatic index, $u_{\rm int}$ is the internal
energy density, and $\ell = -\frac{u_\phi}{u_t}$ is the specific angular momentum, the
conserved quantity associated with the Killing vector $\partial_\phi$ in the
stationary, axisymmetric Schwarzschild spacetime. Since $g_{t\phi}=0$ on a Schwarzschild background, $\ell$ reduces to $g_{\phi\phi}u^\phi = r^2 u^\phi$ at the equator. 
The zeroth velocity component $u^{0}$ is recovered from the primitive velocities $\tilde{u}^i$ via
\begin{equation}
    u^{0} = \frac{\sqrt{1 + g_{ij}\tilde{u}^i \tilde{u}^j}}{\sqrt{-g_{tt}}},
\end{equation}
and the comoving-frame magnetic field strength follows from
$b^2 = g_{ij}B^iB^j / (u^{0})^2$, with $B^i$ the lab-frame magnetic fields.
We quantify the field-weakening effect noted above using the
time-averaged plasma parameter $\langle\beta\rangle$ (Eq.~\ref{avg-beta}) at $r=600M$ and $r=900M$, over the same two averaging windows used in Fig.~\ref{fig:profiles}.
Relative to the \texttt{No-injection} model, $\langle\beta\rangle$ is elevated by a factor of $\sim6$--$12$ in the sustained-injection models (\texttt{Sinus} and \texttt{Const}) at these radii, with the degree of elevation tracking the cumulative injected mass: the \texttt{Decay} model, whose injection rate falls off after $\tau_{\rm decay}=50{,}000\,M$, shows the weakest and most stable
enhancement ($\langle\beta\rangle/\langle\beta\rangle_{\rm no\text{-}inj} \sim 2$--$3$).
Notably, the increase in $\langle\beta\rangle$ exceeds the
corresponding increase in $\langle\rho\rangle$ at the same radii by a factor of a few, indicating that the injected
material does not merely add gas pressure to an otherwise unchanged field, but measurably weakens the local field strength itself --consistent with direct dilution of the pre-existing flux by advected, unmagnetized material.
This effect is confined to $r\gtrsim 600\,M$: at $r=200\,M$, closer to the black hole, $\langle\beta\rangle$ in the injection models returns to values comparable to or below the \texttt{No-injection} case, suggesting that by this radius the injected material has either been reprocessed by MRI-driven turbulence or has not yet been advected inward within the simulated duration.

\begin{figure}
    \centering
    \includegraphics[width=\linewidth]{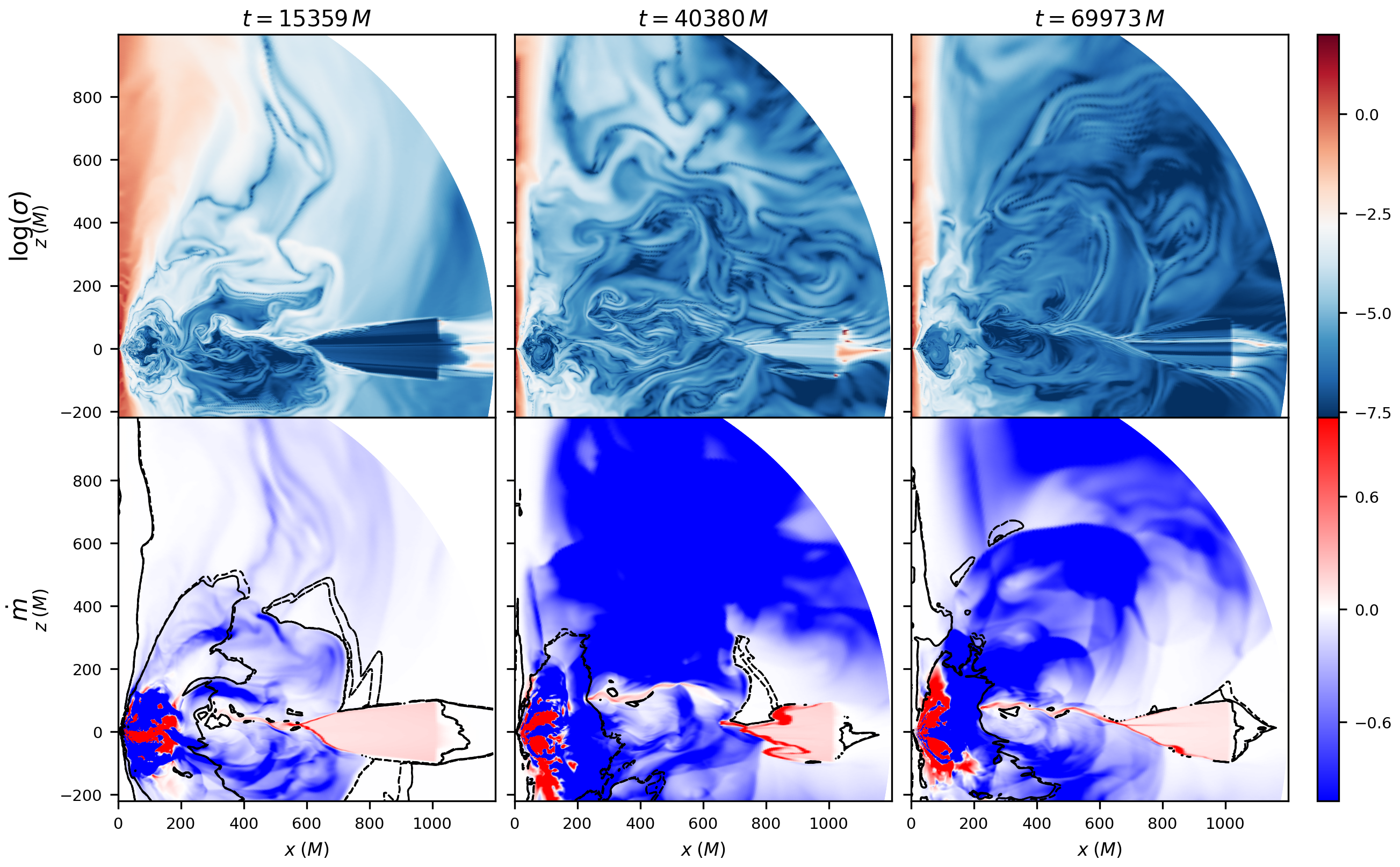}
    \caption{Poloidal ($x$--$z$) snapshots of the magnetization
$\sigma = b^2/\rho$ (top row, log scale) and the local radial mass flux $\dot m$ (bottom row, linear scale, saturated at $\pm1$) for the \texttt{Sinus} model, shown at three representative times as labeled above each column. 
Positive (negative) $\dot m$ indicates inflowing (outflowing) material. The black filled circle marks the black hole horizon. Black contours in the bottom row mark the bound/unbound boundary (Bernoulli parameter $Be=1$), separating gravitationally bound accreting material from unbound outflowing material. Colorbars to the right of each row apply to all three panels in that row.}
    \label{fig:sigma_mdot}
\end{figure}

The bottom row of Fig.~\ref{fig:sigma_mdot} shows the local mass flux at each grid cell defined as 
\begin{equation}
    \dot m(r,\theta) = -\sqrt{-g}\,\rho\,u^r,
    \label{eq:mdot-local}
\end{equation}
evaluated pointwise rather than summed over $\theta$ at fixed $r$. 
We note that the explicit sign flip relative to $\dot M(r)$: because $u^r<0$ for infalling material, $\dot M<0$ denotes accretion in the integrated convention (Eq.~\ref{eq:mdot-integrated}), whereas the extra minus sign
in Eq.~\ref{eq:mdot-local} makes $\dot m>0$ denote inflow and $\dot m<0$ denote outflow -- the convention used throughout
Fig.~\ref{fig:sigma_mdot} and stated in its caption. 
This sign convention was chosen so that inflowing (bound, accreting) and outflowing (unbound, wind-driven) material map onto visually intuitive colors in the spatial plot, at the cost of an explicit sign difference from the integrated $\dot M(r)$ used elsewhere in this section; we flag this explicitly to avoid confusion between the two quantities.
\begin{figure}
    \centering
    \includegraphics[width=\linewidth]{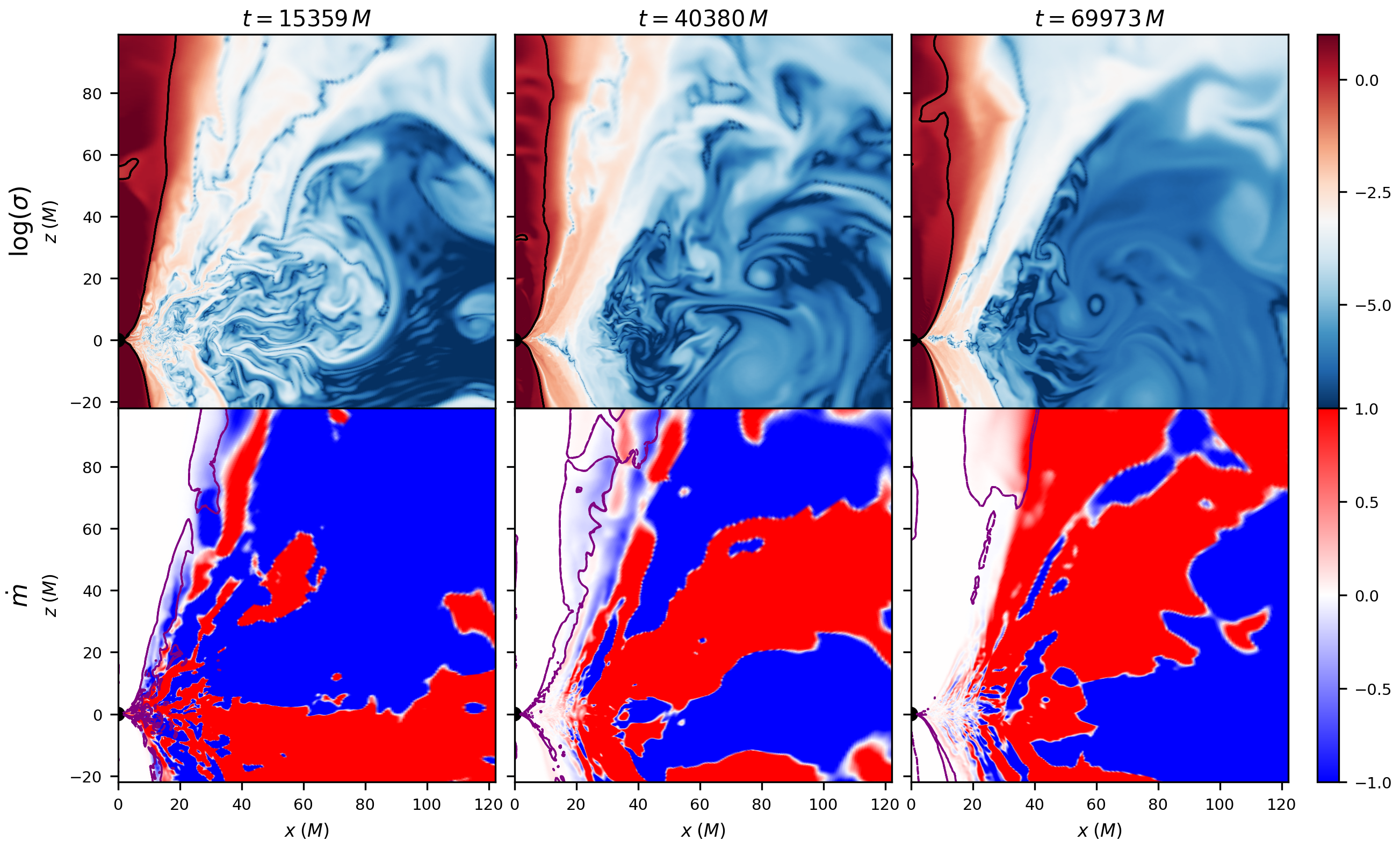}
     \caption{Same as Fig.~\ref{fig:sigma_mdot}, but zoomed into the near-horizon region, with the $\sigma=1$ boundary (solid black line) also marked in the top row, separating the magnetically-dominated funnel ($\sigma>1$) from the matter-dominated disk and wind ($\sigma<1$). $Be=1$ contours are shown in the bottom row.}
    \label{fig:sigma_zoom}
\end{figure} 
Figure~\ref{fig:sigma_mdot} shows this dilution directly for the \texttt{Sinus} model. Over the three epochs shown, the magnetization $\sigma$ in the outer disk visibly decreases from $t=15{,}359M$ to $t=69{,}973M$, most prominently in the equatorial regions swept by the expanding, injected material -- consistent with the torus expansion already noted in Fig.~\ref{2d-density} and with the quantitative $\langle\beta\rangle$ enhancement reported above.
Although $\sigma=b^2/\rho$ and $\langle\beta\rangle=2\langle P\rangle/\langle b^2\rangle$ are distinct ratios, both respond to the same underlying weakening of the field: decreasing $\sigma$ and increasing $\beta$ are two sides of the same
effect.
The highest magnetization throughout remains confined to the
polar funnel, as expected for the low-density, force-free-like region bounded by the magnetization ceiling $\sigma_{\max}$
(Section~\ref{sec:methods:code}) and unrelated to the injection itself.
We emphasize that Fig.~\ref{fig:sigma_mdot} shows only the \texttt{Sinus} model and therefore illustrates the mechanism rather than demonstrating, on its own, that the dilution is injection-driven rather than a generic consequence of disk expansion; that distinction is established by the
\texttt{No-injection} comparison already presented above.

The lower row of Fig.~\ref{fig:sigma_mdot} shows a corresponding
structure in the local mass flux $\dot m$. At large radius, the flow is predominantly outflowing and unbound (blue, outside the black $Be=1$ contour), consistent with the diluted, expanding envelope described above.
Within the bound region delineated by the contour -- the dense, turbulent bulk of the torus -- $\dot m$ shows a mixed red/blue structure, indicating that inflowing and outflowing material
coexist locally, as expected for MRI-driven turbulent accretion rather than a coherent large-scale outflow.
This spatial separation -- large-scale unbound outflow at large radius versus small-scale turbulent in/outflow within the bound torus -- foreshadows the picture we develop in Section~\ref{sec:discussion}, in which accretion onto the black hole continues via the turbulent bound component even as the wind dilutes the field supporting it at larger radius.

A zoomed-in view of the same three epochs, restricted to the near-horizon region, is shown in Fig.~\ref{fig:sigma_zoom}. Unlike the turbulent, disordered field structure at large radius (see in Fig.~\ref{2d-density}), the $\sigma=1$ boundary here traces a smooth, parabolic curve confined close to the poles that changes little across the three epochs -- the funnel geometry near the horizon remains stable and ordered even as
the wind reshapes the field at larger radius, consistent with the parabolic, ordered field lines near the horizon, already noted in Section~\ref{sec:results_evol}.
The $Be=1$ boundary shows no discernible spatial relationship to the $\sigma=1$ boundary at this scale: the two contours trace unrelated shapes, indicating that magnetic domination and energetic boundedness are governed by distinct physics near the horizon and need not coincide.
The local mass flux $\dot m$ near the horizon shows a persistently mixed red/blue structure at all three epochs, consistent with ongoing MRI-driven turbulent accretion rather than a single coherent flow direction.

A second, independent signature of the injected material is visible in the specific angular momentum profile $\langle\ell\rangle(r)$ (see in Fig.~\ref{fig:profiles}, middle row). 
Because the injected wind carries zero angular momentum by construction (Eqs.~7--8), material entering the flow at $r_{\rm inj}=1000\,M$ does not corotate with the pre-existing disk, and directly lowers the local $\langle\ell\rangle$ relative to
both the Keplerian value and the \texttt{No-injection} case in the affected region.
This effect is most pronounced in the early-time profiles
($t=10{,}000$--$35{,}000M$; left column of Fig.~\ref{fig:profiles}), where the injection models show a visible localized dip in $\langle\ell\rangle$ that recovers toward the profile of \texttt{No-injection} model at smaller radii, consistent with angular momentum mixing as the zero-angular-momentum material is incorporated into the ambient flow.
Because reduced angular momentum support allows matter to free-fall more efficiently, this dip coincides with a corresponding reduction in the local density $\langle\rho\rangle$ (top row) over the same radial range -- and, since the gas pressure profile tracks the density profile closely under our polytropic-like conditions, this is also why we do not show a separate pressure panel.
 
This angular-momentum/density signature and the magnetization dilution discussed above are complementary but distinct mechanisms, and notably operate on different timescales: the angular-momentum effect is an immediate, early-time consequence of mixing zero-angular-momentum material into the flow, whereas the magnetization dilution builds up cumulatively and is clearest only at late times (see Section~\ref{sec:discussion}). 
Both are direct consequences of injecting matter that carries neither the magnetic field nor the angular momentum of the ambient disk.

\subsection{Power Density Spectrum Analysis} \label{sec:pds}
\begin{figure}
    \centering
    \includegraphics[width=.49\linewidth]{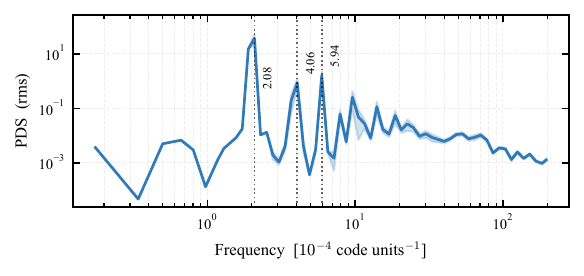}
    \caption{Power density spectrum (PDS) of the mass accretion rate $\dot{M}(t)$ for the \texttt{Sinus} model, measured at $r=900\,M$ over the quasi-steady interval $t\in[10000,70000]\,M$, shown in rms normalization such that $\int P(f)\,df = (\sigma_{\dot M}/\langle\dot M\rangle)^2$. 
    The solid curve is the log-rebinned PDS (bin factor $1.1$ in frequency), and the shaded band shows the $1\sigma$ uncertainty on each bin, estimated as the standard error of the mean of the raw FFT power values averaged into that bin. 
    Vertical dotted lines mark the three most prominent peaks (prominence $>0.3$~dex), which coincide with the fundamental and low harmonics of the imposed sinusoidal injection frequency $f_{\rm drive} =1/P_{\rm inject} = 2.0\times10^{-4}\,M^{-1}$ ($P_{\rm inject}=5000\,M$).}
    \label{fft_sinus}
\end{figure}

To test for a dominant variability timescale imprinted by the sinusoidal mass-injection prescription, we compute the power density spectrum (PDS) of the mass accretion rate $\dot{M}(t)$ measured at $r=900\,M$ for the \texttt{Sinus} model. 
The time series is restricted to the quasi-steady interval $t \in [10000, 70000]\,M$, excluding the initial relaxation transient, and linearly interpolated onto a uniform grid with cadence $\Delta t$ set by the median dump spacing over the selected interval.

After subtracting the sample mean, the series is applied with a Hann window $w(t_n)$ to suppress spectral leakage, and Fourier-transformed via a real FFT to obtain the one-sided power spectrum
\begin{equation}
    P(f_k) = \frac{\left| \sum_n w(t_n)\,\delta\dot{M}(t_n)\,
    e^{-2\pi i f_k t_n}\right|^2}{\langle \dot{M}\rangle^2\, S_2\, \Delta t},
    \qquad S_2 = \sum_n w(t_n)^2,
\end{equation}
using rms normalization, such that $\int P(f)\,df = (\sigma_{\dot M}/ \langle\dot M\rangle)^2$ equals the squared fractional rms variability of the accretion rate.
Bins are subsequently rebinned onto a logarithmically spaced frequency grid, with each bin spanning a factor of 1.1 in frequency, to improve the signal-to-noise ratio of broadband features; uncertainties are estimated from the standard error of the mean within each bin.

Dominant frequencies are identified as the three most prominent local maxima of $\log_{10}P(f)$ (prominence $>0.3$~dex) across the full resolved positive-frequency range. 
The spectrum seen in Fig.~\ref{fft_sinus} presents three statistically significant peaks at
$f_1 = 2.083\times10^{-4}\,M^{-1}$,
$f_2 = 4.060\times10^{-4}\,M^{-1}$, and
$f_3 = 5.944\times10^{-4}\,M^{-1}$, which correspond, respectively, to the fundamental, second, and third harmonics of the imposed injection frequency $f_{\rm drive} = 1/P_{\rm inject} = 2.0\times10^{-4}\,M^{-1}$ (equivalently $P_{\rm inject}=5000\,M$), agreeing with the expected harmonic series to within $4\%$.
The presence of higher harmonics, rather than power confined to the fundamental alone, reflects the nonlinear response of the accretion flow to the periodic mass source: even though the injection term itself is a pure sinusoid, the resulting modulation of $\dot{M}(t)$ is reshaped by the flow's own dynamics before reaching $r=900\,M$, generating harmonic content in the observed spectrum.
This confirms that the sinusoidal injection prescription successfully drives a coherent, periodic response in the accretion rate at large radius, rather than being erased or dominated by stochastic turbulent variability.


We repeat the power density spectrum analysis above at $r=600\,M$ to test how the harmonic content identified at $r=900\,M$ evolves with radius.
Extending the search beyond the three peaks seen in at $r=600\,M$, we identify at $r=900\,M$ a harmonic ladder up to at least the ninth harmonic of the injection frequency: significant peaks appear at $f/f_{\rm drive} \simeq 1.04,\ 2.03,\ 2.97,\ 3.96,\ 4.79,\ 7.01,$ and $9.33$, with prominences ranging from $0.7$ to $5.0$~dex (the fundamental and second harmonic being by far the strongest).
At $r=600\,M$, by contrast, only the fundamental and second harmonic are robustly detected (prominence $>1$~dex), with a fourth-harmonic feature present only marginally ($\lesssim 0.4$--$0.6$~dex, near our detection threshold).

This radial trend -- harmonic content strongest near the injection radius ($r_{\rm inj}=1000\,M$) and progressively weaker at smaller radii -- is consistent with the picture in which nonlinear reshaping of the periodic mass source is generated locally near injection, and is subsequently smoothed by turbulent mixing as the modulated flow advects inward toward the black hole.
The near-fifth-harmonic feature at $r=900M$ ($f/f_{\rm drive}=4.79$, period $t=1044.6\,M$) independently corroborates the sub-peak spacing of $t=1100\,M$ identified directly in the time domain (Section~\ref{sec:results_evol}).

\subsection{Summary of Quantitative Trends}
\label{sec:results_summary}

The preceding diagnostics converge on a consistent cross-model ranking. The harmonic content generated by periodic injection is strongest near the injection radius (a harmonic ladder to $n\approx9$ at $r=900\,M$) and weaker approaching the black hole (only $n\approx2$, marginally $n\approx4$, at $r=600\,M$) -- corroborated independently by the time-domain spike recurrence analysis (see Section~\ref{sec:results_evol}).
The degree of magnetization dilution (Section~\ref{sec:beta_quant}) and the variability of the energy flux at $r=200\,M$ (see Fig.~\ref{edot}) both separate the three injection models identically: \texttt{Decay} shows the weakest effect in both diagnostics ($\langle\beta\rangle\sim2$--$3\times$ baseline; $\dot E$
std $\sim1.3\times$ baseline), while \texttt{Sinus} and \texttt{Const} models -- both sustaining a time-averaged injection rate $\langle\mathcal{T}(t)\rangle=1$ -- show substantially stronger effects in both ($\langle\beta\rangle\sim6$--$12\times$; $\dot E$ std $3.3$--$4.2\times$).
This consistent ranking across independent, separately-computed diagnostics points to a common physical origin, which we address in Section~\ref{sec:discussion}.

\section{DISCUSSION AND CONCLUSION}
\label{sec:discussion}

In this study, We have used two-dimensional, axisymmetric GRMHD simulations of a magnetized torus around a Schwarzschild black hole to study how an MRI-turbulent accretion flow responds to unmagnetized mass injected at $r_{\rm inj}=1000\,M$ with constant, sinusoidal, and exponentially decaying time dependence, compared against a \texttt{No-injection} case.

We found that the sinusoidal injection is not transmitted as a pure tone. The power density spectrum of $\dot M(t)$ at $r=900\,M$ (Section~\ref{sec:pds}) contains a harmonic series of the driving frequency $f_{\rm drive}=2.0\times10^{-4}\,M^{-1}$, reaching at least the ninth harmonic, while at $r=600\,M$ only the second (and marginally the fourth) harmonic is detected.
The nonlinear response of the flow therefore reshapes the periodic signal near its source, and turbulent mixing progressively smooths it as the modulated flow moves inward.

The more consequential result concerns the accretion rate onto the black hole. Despite the continual addition of mass, Fig.~\ref{fig:mdot_phi}(a) shows that $\dot M$ at the horizon in the injection models does not exceed, and is frequently lower than, that of the \texttt{No-injection} model.
We attribute this to dilution of the pre-existing magnetic field: the injected primitives overwrite density, internal energy, and velocity but leave the magnetic field untouched
(Section~\ref{sec:wind_algorithm}), so the added mass is magnetized only through advection with the existing field.
In the time-averaged equatorial profiles (Fig.~\ref{fig:profiles}), $\langle\beta\rangle$ in the sustained-injection models is higher than in no-injection case by a factor of $\sim6$--$12$ at $r=600$--$900\,M$, and comparable to, or slightly below, the value of no-injection case close to the black hole.
The enhancement is strongest where the wind is deposited and
tracks the cumulative injected mass (Section~\ref{sec:beta_quant}), which indicates a weakening of the local field. 
Only the \texttt{Sinus} and \texttt{Const} models, which show the strongest and most sustained dilution, show a sustained decline of the horizon $\dot M$ to $0.1$--$0.6$ of the control value at $t\gtrsim40{,}000\,M$; the \texttt{Decay} model, whose dilution is weak and does not grow, shows no such trend.
We interpret this as unmagnetized injection reducing the field available to sustain MRI-driven stress before the added mass can
accrete, which lowers the efficiency with which it reaches the black hole.
This link between the field dilution at large radius and the
suppression of the horizon accretion rate is so far a correlation: the two appear together in the same models and epochs, but we have not measured a propagation lag between $r=600$--$900\,M$ and the horizon. 
The correspondence appears only at late times ($t\gtrsim40{,}000\,M$), as expected if the diluted material needs a transport time to reach the inner flow; at earlier times all four models are close together.

This mechanism is relevant to systems in which the accretion flow is fed by material of independent magnetic origin, such as wind-accreting high-mass X-ray binaries, symbiotic binaries, and AGN fed by tidal debris or stellar winds in a dense nuclear cluster.
In such cases the captured material need not share the magnetization of the flow it joins, and our results suggest that additional mass supply alone does not guarantee a higher accretion rate if that material is weakly magnetized.

Several caveats apply. The simulations are two-dimensional, which suppresses non-axisymmetric MRI and dynamo processes, and use a non-spinning black hole.
Most importantly for the proposed mechanism, the injected material carries no magnetic field by construction, whereas
real winds are usually magnetized to some degree and a weak field of their own could reinforce rather than dilute the existing flux. 
The runs also span only $t=70{,}000\,M$, which may be too short to tell whether the horizon suppression is transient or persistent.
Magnetized-wind injection, three-dimensional runs, spinning black holes, and longer integrations are the natural next steps.

In conclusion, two-dimensional GRMHD simulations show that externally injected, unmagnetized mass affects an MRI-turbulent accretion flow in two ways. 
First, periodic injection is converted by the flow into a harmonic series that is strongest near the injection radius and damped toward the black hole.
Second, sustained injection dilutes the large-scale magnetic field, raising the plasma $\beta$ by a factor of about $6$--$12$ at $r=600$--$900\,M$ in the sustained-injection models, and this is accompanied by a suppression of the horizon accretion rate to $0.1$--$0.6$ of the control value at late times, which is absent for the transient (decaying)
injection.
Adding mass at large radius therefore does not by itself raise
the accretion rate onto the central object when the added material is unmagnetized.
Testing whether the suppression is causal and persistent requires magnetized-wind injection, three-dimensional runs, and longer integrations.

\section*{Acknowledgments}
The simulations in this work were performed on the computing resources of the Ulugh Beg Astronomical Institute of the Uzbekistan Academy of Sciences.
Y.M. is supported by the National Key Research and Development Program of China (grant no. 2023YFE0101200), the National Natural Science Foundation of China (grant nos.12273022, 12511540053, W2641030), and the Shanghai Municipality Orientation Program of Basic Research for International Scientists (grant no.22JC1410600). B.A. is supported by the National Natural Science Foundation of China (NSFC) under Grant No. U2541210.

\appendix

\section{MRI Quality Factor}
\label{sec:mri_quality}
\begin{figure}
    \centering
    \includegraphics[width=0.5\linewidth]{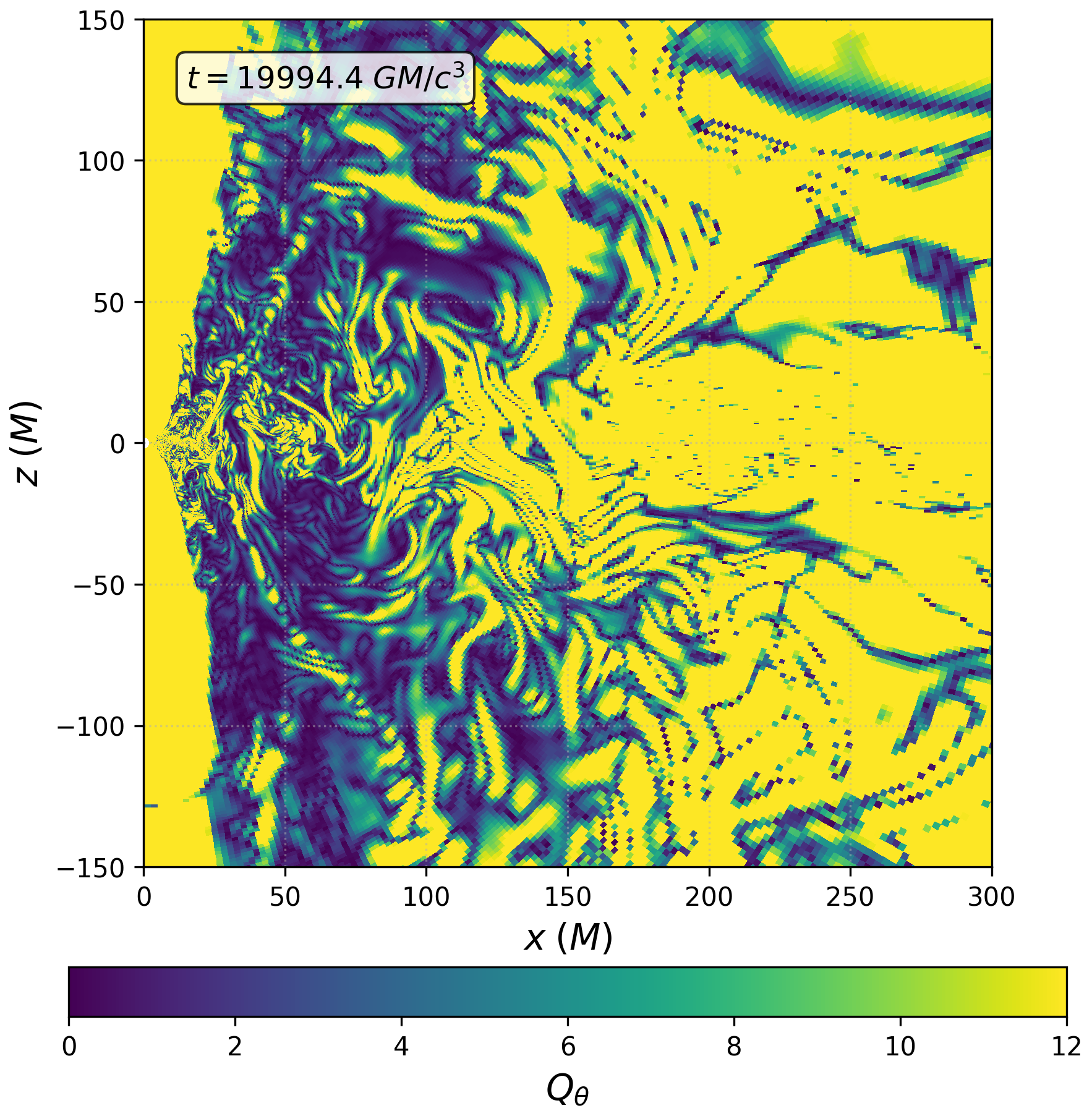}
    \caption{Snapshot of the MRI quality factor $Q_\theta$ (Eq.~\ref{eq:qtheta}) in the poloidal ($x$--$z$) plane at $t \approx \text{20 000}\,M$, for \textit{Const} model. The region inside $r < 2M$ is masked to exclude the horizon. }
    \label{mri-fig}
\end{figure}
To assess whether the numerical simulations have enough resolution to capture the growth of the MRI in the disk, we compute the quality factor $Q_\theta$, which measures the
number of grid cells per fastest-growing MRI wavelength in the
$\theta$-direction \citep{Hawley2011}. Following the convention used in \texttt{HARM}, we define
\begin{equation}
    Q_\theta = \frac{2\pi\,\lvert b^\theta \rvert}
    {\Omega\,\Delta x^{2}\,\sqrt{\rho h + b^2}} ,
    \label{eq:qtheta}
\end{equation}
where $b^\mu$ is the magnetic field four-vector in the fluid frame, $\Omega = u^\phi/u^t$ is the fluid angular velocity, $\Delta x^{2}$ is the native (coordinate) grid spacing in the $\theta$-direction, $\rho h$ is the enthalpy density with specific enthalpy $h = 1 + \Gamma u/\rho$ for an ideal
gas with adiabatic index $\Gamma$, and $b^2 \equiv b_\mu b^\mu$ is (twice) the magnetic pressure.
We evaluate $b^\theta$ and $\Delta x^{2}$ both in the native coordinate basis; the metric factor $\sqrt{g_{\theta\theta}}$ that converts each to proper units cancels in the ratio, so no additional coordinate transformation is required.
The fluid four-velocity $u^\mu$ is obtained from the primitive relative velocity $\tilde u^i$ via $u^t = \gamma/\alpha$, with $\gamma = \sqrt{1+g_{ij}\tilde u^i \tilde u^j}$ and lapse $\alpha$, following the standard \texttt{HARM} primitive-to-4-velocity transformation \citep{Gam-etal:2003:APJ:}. 
A simulation is considered adequately resolved where $Q_\theta \gtrsim 10$, and under-resolved where $Q_\theta \lesssim 6$ \citep{Porth2019}.
In Fig.~\ref{mri-fig}, we have plotted the MRI quality factor $Q_\theta$ for the \texttt{Const} model at the early period of the time evolution.
To confirm that this snapshot is representative, we compute the median $Q_\theta$ over the resolved disk body ($r>5M$, excluding the horizon and the low-density, highly magnetized funnel where $\sigma\ge1$) for all four models at a comparable time ($t\approx20{,}000$--$23{,}000\,M$).
The median $Q_\theta$ ranges from $13.0$ (\texttt{Sinus}) to $18.3$ (\texttt{No-injection}), with the density-weighted fraction of the disk body matching the resolved threshold ($Q_\theta\ge10$) ranging from $29\%$--$33\%$, and the fraction falling below the under-resolved threshold ($Q_\theta\le6$) ranging from $54\%$--$57\%$, in all four models.
This consistency indicates that the wind-injection process does not measurably alter the overall numerical resolution of the MRI, justifying our use of a single representative snapshot; we do not claim the disk is uniformly well-resolved by this measure; a majority of the density-weighted disk body falls below the nominal $Q_\theta\ge10$ threshold in every model, a limitation shared equally across all four and therefore not specific to any injection profile.

\def\prc{Phys. Rev. C}
\def\pre{Phys. Rev. E}
\def\prd{Phys. Rev. D}
\def\jcap{Journal of Cosmology and Astroparticle Physics}
\def\apss{Astrophysics and Space Science}
\def\mnras{Monthly Notices of the Royal Astronomical Society}
\def\apj{The Astrophysical Journal}
\def\aap{Astronomy and Astrophysics}
\def\actaa{Acta Astronomica}
\def\pasj{Publications of the Astronomical Society of Japan}
\def\apjl{Astrophysical Journal Letters}
\def\pasa{Publications Astronomical Society of Australia}
\def\nat{Nature}
\def\physrep{Physics Reports}
\def\araa{Annual Review of Astronomy and Astrophysics}
\def\apjs{The Astrophysical Journal Supplement}
\def\aapr{The Astronomy and Astrophysics Review}
\def\procspie{Proceedings of the SPIE}

\bibliography{reference}
\bibliographystyle{aasjournal}

\end{document}